\documentclass[letterpaper,twocolumn,10pt]{article}
\usepackage{enumitem}
\usepackage{float}
\usepackage{usenix2019_v3}
\usepackage{graphicx}
\usepackage{amsmath,amssymb}
\usepackage{booktabs}
\floatstyle{ruled}
\newfloat{algorithm}{tbp}{loa}
\floatname{algorithm}{Algorithm}
\floatstyle{plain}
\usepackage{pifont}

\usepackage{titlesec}
\titlespacing*{\section}{0pt}{0.8ex}{0.5ex}
\titlespacing*{\subsection}{0pt}{0.6ex}{0.4ex}

\begin{document}
%-------------------------------------------------------------------------------

%don't want date printed
\date{}

\title{\Large\bf DeciTrain: Scheduling Decentralized LLM Training with Specialized Decision Models}
% AUTHOR: Supply the author block for the appropriate submission stage.
\author{
  Zihan Chang, Shuibing He, Weixu Zong, Wenjiong Wang\\
Zhejiang University\\
  %\texttt{\{email1, email2\}@xxx.edu}
}

\maketitle
 
%-------------------------------------------------------------------------------

\begin{abstract}
Scheduling large language model (LLM) training on decentralized GPU clusters is challenging under heterogeneous devices, nonuniform networks, and changing workloads.
Existing schedulers adapt at high cost: optimization-based methods require heavy re-profiling, reinforcement learning incurs costly exploration, and LLM-assisted schedulers add high inference latency.
%Decision models can guide scheduling under changing conditions without retraining and with much lower inference overhead than general-purpose LLMs, yet configuration complexity, non-trivial call latency, and uncertain performance gains prevent their direct use.
Specialized decision models can select among bounded candidates without retraining and with much lower inference overhead than general-purpose LLMs, yet configuration complexity, non-trivial call latency, and uncertain performance gains prevent their direct use.

We therefore propose \textbf{DeciTrain}, the first decision-model-assisted scheduler for decentralized LLM training, which makes specialized decision models practical through three systems mechanisms.
Its \emph{constraint-preserving decision compiler} narrows the search to a few feasible candidates and highlights their key differences.
Its \emph{uncertainty-aware orchestrator} uses two gates to decide when to invoke the model and when to accept its choice, avoiding wasted latency and harmful overrides.
Its \emph{paired feedback calibrator} combines live measurements with matched-load replays to update performance estimates and calibrate both gates as conditions shift.
With separately budgeted calibration, DeciTrain reduces
mean job completion time by 15.5\% and 13.0\% over
SpiderFlow and Sia on communication-sensitive and
dynamic workloads, respectively. %Our code and simulator are available at \url{https://anonymous.4open.science/r/DeciTrain-FBFB/}.
\end{abstract}

\section{Introduction}
\label{sec:introduction}

Decentralized GPU clusters aggregate heterogeneous GPUs across nonuniform networks to support large language model (LLM) training~\cite{spiderflow2026,yuan2022decentralized}.
Scheduling these workloads is challenging because even under the same GPU budget, different GPU placements, parallelism strategies, and microbatch sizes can yield substantially different performance---for example, faster GPUs may suffer slower cross-node communication~\cite{miao2022galvatron, chang2026frenzy}.
Moreover, frequent shifts in network conditions, workloads, and resource availability can quickly render previously efficient configurations suboptimal.

\begin{figure}[t]
  \centering
  \includegraphics[width=\columnwidth]{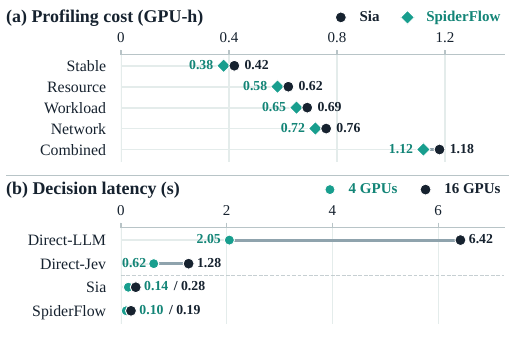}
  \caption{
  Two costs on the dynamic workload (\S\ref{subsec:experimental_setup}). (a)~Profiling GPU-hours
for Sia and SpiderFlow (opt.-based) across the stable condition and four
environment shifts on 16 GPUs. (b)~Mean end-to-end decision latency
at 4 and 16 GPUs, comparing always-on model baselines (Qwen3-8B/Direct-LLM and
Jev/Direct-Jev) against conventional schedulers.}
  \label{fig:moti_existing}
\end{figure}

Existing schedulers struggle to handle these dynamics at low cost.
\emph{Optimization-based schedulers}~\cite{gavel2020,sia2023,spiderflow2026} rely on environment-specific performance models that turn stale as conditions shift, requiring repeated profiling; a combined environment shift raises the profiling costs of Sia and SpiderFlow to 2.8$\times$ and 2.9$\times$ their stable levels (Figure~\ref{fig:moti_existing}(a)).
\emph{Reinforcement learning (RL)-based schedulers}~\cite{decima2019,rltune2025} learn through trial-and-error exploration, which is costly across large, coupled configuration spaces~\cite{dulac2021,park2019}.
\emph{LLM-assisted schedulers}~\cite{schedmate2025,asap2025} avoid re-profiling via pretrained knowledge, but processing complex cluster states and candidate
configurations incurs high inference latency---6.42\,s on 16 GPUs, or 23--33$\times$ that of optimization-based schedulers (Figure~\ref{fig:moti_existing}(b)).
In short, conventional schedulers are fast but brittle under shifts, whereas RL- and LLM-based schedulers generalize better only by paying heavy overhead on every decision.

\noindent\textbf{Key insight.}
We can break this trade-off because decentralized training scheduling splits into two subproblems:
\emph{deterministic resource control} (admission, GPU budgeting, and feasibility checks) and \emph{uncertain configuration ranking} (choosing placements and parallelism under incomplete or stale profiles). Conventional schedulers already excel at deterministic control and easy cases---fast (0.19--0.28\,s) and accurate (2.4--2.8\% regret)---failing mainly on ambiguous or shifted cases (1.12--1.18\,GPU-h profiling cost and 12.1--20.4\% regret, Figures~\ref{fig:moti_existing} and~\ref{fig:moti_decision}(b)). Decision models (DMs) fit this exact gap: Jev~\cite{typesafe_jev} cuts
regret to 4.8--8.3\% on those hard cases without costly re-profiling while lowering 16-GPU latency by 80.1\% over direct LLM scheduling (1.28\,s vs.\ 6.42\,s). It achieves this by combining pretrained scheduling knowledge with a bounded \emph{Choice} that selects among finite candidates rather than generating a full plan. Yet even Jev incurs 4.6--6.7$\times$ the decision latency
of conventional schedulers. 
%The opportunity is thus to retain conventional scheduling as the fast path and invoke a DM selectively when expected gains justify its cost.
%The key is to let conventional schedulers handle routine decisions and use DMs when their expected benefits outweigh their costs.

Based on this insight, we propose \textbf{DeciTrain}, to the best of our
knowledge, the first decision-model-assisted scheduler for decentralized
LLM training. DeciTrain retains conventional resource management while
selectively consulting Jev to pick training configurations, combining
high adaptability and decision quality with low overhead
(Table~\ref{tab:paradigm_comparison}). Realizing this selective
collaboration in practice, however, introduces three systems challenges.

\noindent\textbf{Challenges.}
\emph{First, mismatch between complex scheduling states and 
bounded decision inputs.} Training scheduling involves tightly 
coupled resource and execution choices, whereas DMs require 
bounded, structured inputs that expose candidate differences.
Figure~\ref{fig:moti_decision}(a) shows that structured 
representations reduce mean regret from 15.8\% to 3.2\%.
The challenge is to bound decision inputs while preserving 
scheduling constraints and performance-critical information.
%\emph{First, complex and unstructured scheduling information does not meet decision models’ need for well-organized inputs.} Effective decision-model inference requires clearly organized inputs that expose differences among candidates. However, raw scheduling states in decentralized GPU clusters contain extensive information about GPUs, network links, and workloads, without organizing it into clearly comparable training configurations. Directly feeding these states into the model can degrade decision quality.
\emph{Second, uncertain benefits of model assistance.}
In easy scenarios, conventional schedulers achieve decision
quality comparable to Jev with much lower decision latency.
In ambiguous or shifted scenarios, however, Jev can achieve
substantially lower decision regret
(Figures~\ref{fig:moti_existing}(b) and~\ref{fig:moti_decision}(b)).
Yet its recommendations are not always superior.
The scheduler must therefore determine both \emph{when to invoke}
the model and \emph{when to accept} its recommendations.
\emph{Third, incomplete execution feedback.}
Each scheduling decision reveals only the performance of
the executed configuration, leaving alternative outcomes
unobserved. Without comparable performance measurements
of both conventional and model-recommended configurations,
the scheduler cannot reliably assess the benefits of model
assistance. Figure~\ref{fig:moti_decision}(c) shows that
isolated replay incurs a 26.7\% false override rate,
compared with 7.1\% under matched-load replay.

\begin{table}[t]
\centering
\caption{Qualitative comparison of representative scheduling
paradigms in dynamic training environments.}
\label{tab:paradigm_comparison}
\small
\setlength{\tabcolsep}{3pt}
\renewcommand{\arraystretch}{1.2}
\begin{tabular}{@{}lcccc@{}}
\toprule
\textbf{Paradigm} &
\shortstack{\textbf{Adapt-}\\\textbf{ability}$\uparrow$} &
\shortstack{\textbf{Exploration}\\\textbf{Cost}$\downarrow$} &
\shortstack{\textbf{Decision}\\\textbf{Cost}$\downarrow$} &
\shortstack{\textbf{Decision}\\\textbf{Quality}$\uparrow$} \\
\midrule

Opt.-based\cite{sia2023,spiderflow2026}& Limited & Low & Low & Medium \\

RL-based~\cite{decima2019,rltune2025}
& Limited & High & Low & Medium \\

Direct LLM~\cite{dynaschedbench2026}
& Moderate & Low & High & Variable \\

Direct DM (Jev)& Moderate & Low & Medium & Medium \\

\midrule
\textbf{DeciTrain} &
\textbf{High} &
\textbf{Low} &
\textbf{Low--Med.} &
\textbf{High} \\
\bottomrule
\end{tabular}
\end{table}

\noindent\textbf{Three technical ideas.}
DeciTrain addresses these challenges through a
\emph{compile--decide--calibrate} loop.
(1)~\emph{Constraint-preserving decision compilation.}
To bridge the input mismatch, DeciTrain exploits dependencies
among resource and execution choices to prune infeasible
configurations and construct bounded decision inputs,
while preserving scheduling constraints and performance-critical
information such as GPU characteristics and communication paths.
(2)~\emph{Uncertainty-aware decision orchestration.}
To exploit model assistance selectively, DeciTrain introduces
two decision gates: an invocation gate that determines whether
the expected performance gain justifies the inference cost,
and an acceptance gate that determines whether sufficient
evidence supports overriding the conventional choice with
the model's recommendation.
(3)~\emph{Paired feedback calibration.}
To overcome incomplete execution feedback, DeciTrain
compares conventional and model-recommended configurations
through matched replays under equivalent training work
and comparable background loads.
Live measurements update performance profiles, while
paired measurements calibrate both decision gates,
enabling adaptation to environmental changes.

\noindent\textbf{Results.}
We evaluate DeciTrain on an eight-node heterogeneous cluster
with 16 GPUs and through trace-driven simulations scaling
to 128 GPUs.
DeciTrain reduces mean job completion time (JCT) by 15.5\%
over SpiderFlow on communication-sensitive workloads and
13.0\% over Sia on dynamic workloads, invoking the decision
model on only 31\% of dynamic-workload decisions.
After a combined environment shift, DeciTrain reduces mean
JCT from approximately 268\,s to 211\,s within eight rounds.

\noindent\textbf{Contributions.}
\begin{itemize}
    \item We present \textbf{DeciTrain}, the first
    decision-model-assisted scheduling architecture for
 decentralized LLM training, making specialized decision
 models practical by pairing deterministic resource management
    with constraint-preserving compilation and uncertainty-aware orchestration.
    \item We design a constraint-preserving decision compiler,
    an uncertainty-aware orchestrator, and paired feedback
    calibration for efficient and reliable model assistance.
    \item We implement and evaluate DeciTrain on a heterogeneous
    GPU cluster and through large-scale trace-driven simulations,
    showing practical JCT and profiling savings over state-of-the-art schedulers and local rankers, while also generalizing to schema-constrained LLMs.
\end{itemize}

\section{Background}
\label{sec:background}

\subsection{Decentralized LLM Training}
\label{subsec:decentralized_training}

\noindent\textbf{Heterogeneous resources and nonuniform topology.}
Decentralized GPU clusters combine devices with different
compute rates and memory capacities, connected by links with
varying bandwidths and latencies~\cite{park2020hetpipe,ye2024asteroid}. Training performance therefore
depends not only on GPU count but also on placement and
communication paths.

\noindent\textbf{Coupled training configurations.}
A training configuration specifies GPU placement, rank mapping,
parallelism degrees, microbatch size, and gradient accumulation.
These interdependent choices determine memory consumption,
computation efficiency, and communication cost~\cite{spiderflow2026,wang2023topoopt,li2022amp,fan2021dapple}.
Even with the same GPUs, different configurations can yield
substantially different performance. For example, mapping
tensor-parallel ranks within a node keeps collectives on local
links, whereas distributing them across nodes introduces
network communication.

\subsection{Jev for Decision Making}
\label{subsec:decision_models}

Unlike general-purpose LLMs designed for open-ended
text generation, decision models specialize in bounded
decision-making tasks.
Jev~\cite{typesafe_jev}, a specialized decision model,
answers \emph{typed questions} over a supplied structured
state through three primitives:
\emph{Choice} selects from finite alternatives,
\emph{Score} evaluates an ordinal rubric, and
\emph{Noul} evaluates a Boolean condition.
While general-purpose LLMs can also use constrained
decoding~\cite{beurer2023prompting,scholak2021picard,changinquant}, Jev exposes bounded decisions through its
native interface, avoiding free-form plan generation.
DeciTrain uses \emph{Choice} to compare feasible
training configurations.

\subsection{Scheduling for Decentralized Training}

\noindent\textbf{Configuration selection.}
Given a selected job and its GPU budget, the scheduler
chooses a training configuration based on the current
resource state and estimated performance~\cite{dadamis2025ignite,nie2024cannikin}, following a predict-then-optimize paradigm ~\cite{elmachtoub2022smart}.
A feasible configuration must satisfy memory, parallelism,
and resource constraints while preserving existing
reservations.
Efficient configuration selection contributes to minimizing
mean job completion time (JCT).

\noindent\textbf{Performance uncertainty.}
Checking whether a configuration is legal is straightforward from the current cluster state, whereas predicting which legal option will run fastest is much harder.
Past measurements are often missing or turn stale as network traffic, competing jobs, and available GPUs change, making once-fast choices slow~\cite{cao2024crux}.
Moreover, running one configuration reveals only its own speed---not how fast unchosen candidates would have run---making it hard to keep performance estimates accurate~\cite{causalsim2023,swaminathan2015counterfactual}.

\begin{figure}[t]
  \centering
  \includegraphics[width=\columnwidth]{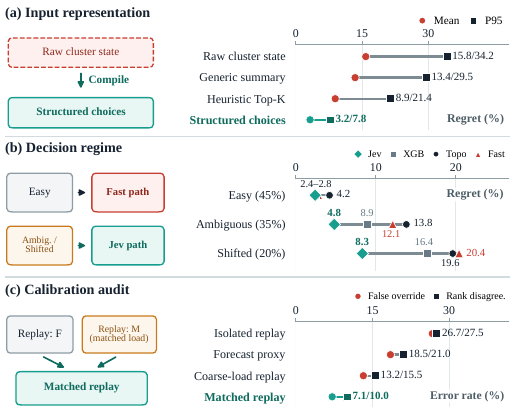}
\caption{Three systems challenges of decision-model scheduling
on DW-Dynamic. Regret measures excess step time over the best
measured legal plan (lower is better).
(a) Structured choices reduce regret over raw snapshots,
generic summaries, and heuristic top-$K$ tuples.
(b) Conventional selectors perform well in easy cases, while Jev
reduces regret in ambiguous and shifted cases.
(c) Matched-load paired replays reduce false overrides and rank
disagreement relative to isolated replay, forecast proxies,
and coarse-load replay.}
  \label{fig:moti_decision}
\end{figure}

\section{Motivation}
\label{sec:motivation}

To understand why existing schedulers fall short under cluster dynamics and what is required to make decision-model assistance practical, we benchmark representative approaches on our 16-GPU dynamic workload (\S\ref{subsec:experimental_setup}) and analyze the resulting systems challenges.

\subsection{Limitations of Existing Schedulers}
\label{subsec:existing_limitations}

\noindent\textbf{Optimization-based schedulers.}
Optimization-based schedulers~\cite{gavel2020,sia2023,spiderflow2026,peng2018optimus} rely on environment-specific performance models to evaluate GPU placements and training configurations.
When network bandwidth, competing traffic, or resource availability shifts, a previously profiled configuration can remain valid yet suffer severe synchronization slowdowns, forcing the scheduler to burn GPU capacity on re-profiling to refresh its performance model.
Figure~\ref{fig:moti_existing}(a) quantifies this overhead: compared with 0.42 (Sia) and 0.38 (SpiderFlow) GPU-hours under stable conditions, single-factor shifts (link, load, or GPU changes) raise profiling cost to 0.58--0.76 GPU-hours, and a combined shift pushes it to 1.18 (2.8$\times$) and 1.12 (2.9$\times$) GPU-hours, respectively.

\noindent\textbf{RL-based schedulers.}
Reinforcement learning (RL)-based schedulers~\cite{decima2019,rltune2025} avoid explicit performance modeling by learning scheduling policies through exploration.
In decentralized LLM training, however, GPU placements, parallelism strategies, and microbatch sizes form a large, tightly coupled action space.
Whenever cluster topology or workload mix changes, previously learned policies become stale, and re-exploring this coupled space requires many costly training trials before the policy recovers~\cite{park2019,dulac2021}.

\noindent\textbf{LLM-assisted schedulers.}
LLM-assisted schedulers~\cite{schedmate2025,asap2025} draw on pretrained knowledge to generalize across unseen conditions without extensive re-profiling or exploration.
However, feeding full job queues, cluster topologies, and candidate descriptions to a general-purpose LLM puts heavy inference latency on the scheduling critical path.
As shown in Figure~\ref{fig:moti_existing}(b), scaling from 4 to 16 GPUs raises mean decision latency for a direct LLM baseline (Qwen3-8B) from 2.05\,s to 6.42\,s---23--33$\times$ higher than conventional schedulers (0.28\,s for Sia and 0.19\,s for SpiderFlow).

\noindent\textbf{Opportunity: specialized decision models.}
Decision models such as Jev~\cite{typesafe_jev} open a promising middle ground: they retain pretrained generalization---avoiding costly re-profiling and RL exploration---while replacing open-ended plan generation with a bounded \emph{Choice} primitive over finite candidates.
As shown in Figure~\ref{fig:moti_existing}(b), this bounded interface cuts 16-GPU decision latency by 5$\times$ over direct LLMs (from 6.42\,s to 1.28\,s; 0.62\,s at 4 GPUs).
However, faster inference alone does not make a decision model a drop-in replacement for conventional schedulers: at 4.6--6.7$\times$ the latency of Sia and SpiderFlow, invoking Jev unconditionally still adds unnecessary overhead on routine decisions where conventional selectors already perform well.
The real opportunity is therefore to \emph{complement} rather than replace conventional scheduling---keeping the fast path by default and invoking a decision model selectively when its generalization pays off.

\subsection{Challenges in Decision-Model-Assisted Scheduling}
\label{subsec:decision_challenges}

Realizing this selective model assistance in practice, however, introduces three systems challenges.

\noindent\textbf{Challenge 1: Mismatch between scheduling states and bounded decision inputs.}
Training configurations couple GPU placement, parallelism degrees, memory bounds, and communication paths into a large constrained space, whereas a decision model's \emph{Choice} interface accepts only a small set of discrete options.
Bridging this gap without losing performance-critical distinctions is nontrivial: even two legal plans with identical GPU counts and parallelism degrees can route frequent collectives over links with vastly different bandwidth or congestion.
Naive encodings therefore incur high decision regret (excess step time over the oracle-best legal plan; Figure~\ref{fig:moti_decision}(a)): raw cluster snapshots bury these distinctions in unrelated state (15.8\% mean / 34.2\% P95), generic summaries erase them (13.4\% / 29.5\%), and uncompiled heuristic top-$K$ tuples leave link differences implicit (8.9\% / 21.4\%).
In contrast, compiling structured, constraint-valid candidate representations that explicitly expose each candidate's communication paths and configuration mappings cuts regret to 3.2\% (7.8\% P95).

\noindent\textbf{Challenge 2: Uncertain benefits of model assistance.}
Even with structured candidate inputs, querying a decision model is not uniformly beneficial across scheduling decisions.
As shown in Figure~\ref{fig:moti_decision}(b), 45\% of decisions on our dynamic workload fall into an \emph{Easy} regime where conventional selectors (\emph{Fast} and \emph{Topo}) already perform well (2.4--4.2\% regret), whereas invoking Jev here pays 4.6--6.7$\times$ higher latency for negligible gain (Figure~\ref{fig:moti_existing}(b)).
In contrast, in \emph{Ambiguous} (35\%) and \emph{Shifted} (20\%) regimes---where candidate margins are tight or recent shifts outdate historical profiles---conventional selectors incur 12.1--20.4\% regret, and an offline ML ranker (\emph{XGB}) still suffers 8.9--16.4\%.
Here, Jev cuts regret to 4.8--8.3\% by using pretrained knowledge of GPU and network bottlenecks rather than relying only on fresh profiling data.
Thus, conventional scheduling fits \emph{Easy} cases while Jev helps in \emph{Ambiguous} and \emph{Shifted} cases; yet Jev is not always right even in hard cases---because general knowledge cannot capture every runtime detail (e.g., sudden background traffic), its choice can still be slower than \emph{Fast}.
A practical scheduler must therefore decide both \emph{when to invoke} the model and \emph{when to accept} its recommendation.

\noindent\textbf{Challenge 3: Incomplete execution feedback.}
Deciding when to invoke Jev and when to accept its choice requires knowing whether its recommendation actually runs faster than the conventional choice under current cluster conditions.
However, each dispatched decision executes only one configuration, revealing its runtime while leaving the unchosen alternative unobserved.
Approximating the unchosen plan under mismatched conditions misleads calibration (Figure~\ref{fig:moti_decision}(c)): replaying it on idle GPUs (\emph{Isolated replay}) incurs 26.7\% false overrides / 27.5\% rank disagreement, while analytical models (\emph{Forecast proxy}, 18.5\% / 21.0\%) and coarse utilization matching (\emph{Coarse-load replay}, 13.2\% / 15.5\%) still suffer high errors because they miss concurrent background traffic.
In contrast, pairing replays of both choices under identical training work and matched background load (\emph{Matched replay}) cuts false overrides to 7.1\% and rank disagreement to 10.0\%.

\noindent\textbf{From challenges to design.}
These three challenges are tightly coupled and directly motivate DeciTrain's
\emph{compile--decide--calibrate} architecture (\S\ref{sec:design}):
constraint-preserving compilation turns complex scheduling states into compact,
informative legal choices (\S\ref{subsec:decision_compiler});
two-gate orchestration decides when to invoke Jev and when to accept its
recommendation (\S\ref{subsec:adaptive_orchestration}); and
matched-load paired replays keep profiles and both gates calibrated as cluster
conditions shift (\S\ref{subsec:feedback_calibration}).

\begin{figure*}[t]
  \centering
  \includegraphics[width=\textwidth]{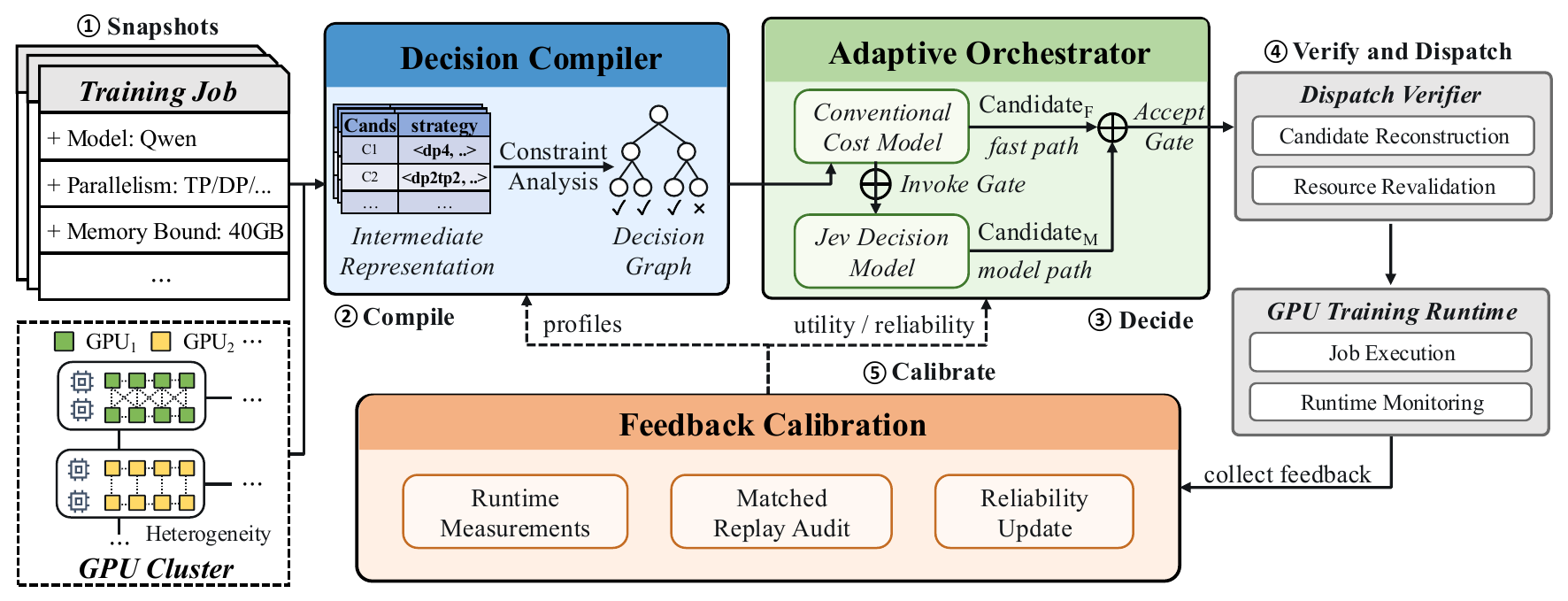}
\caption{Overview of DeciTrain. Given a job and its GPU budget, DeciTrain \textcircled{1} snapshots the job and cluster state, \textcircled{2} compiles feasible candidates, and \textcircled{3} selectively invokes Jev to choose a configuration. It then \textcircled{4} verifies the selected candidate before dispatch and uses runtime measurements and matched replays to calibrate future decisions \textcircled{5}.}
  \label{fig:decitrain_overview}
\end{figure*}

\section{DeciTrain Design}
\label{sec:design}

DeciTrain leaves job admission and GPU budgeting to the host scheduler and runs a \emph{compile--decide--calibrate} loop to select training configurations within the assigned budget.

\subsection{System Overview}
\label{subsec:system_overview}

As shown in Figure~\ref{fig:decitrain_overview},
DeciTrain operates in five main steps.
\textcircled{1}~\emph{Snapshots.}
At each scheduling event, DeciTrain records the job requirements
and current GPU cluster state, including the model, parallelism
options, memory bound, GPU types, and network connectivity.
The host's GPU budget and existing reservations remain unchanged.
\textcircled{2}~\emph{Compile.}
The decision compiler uses this snapshot to generate legal
candidate configurations.
It removes choices that violate memory, parallelism, or
resource constraints, while preserving GPU and network
information needed to distinguish different placements.
\textcircled{3}~\emph{Decide.}
The adaptive orchestrator first obtains a fast candidate $F$
from the conventional cost model.
An invocation gate determines whether to consult Jev, which
can return an alternative candidate $M$ through its
\emph{Choice} primitive.
An acceptance gate then selects between $F$ and $M$ based
on their expected performance and available evidence.
If model assistance is unnecessary or its recommendation
is not sufficiently reliable, DeciTrain retains $F$.
\textcircled{4}After the decision, the dispatch verifier reconstructs the
selected candidate and rechecks current resource availability
before execution.
\textcircled{5}During execution, DeciTrain collects runtime measurements
and performs matched replay audits to update performance
profiles and calibrate both decision gates.

%For a fair comparison, all candidates use the same job state, global batch size, sequence length, and precision. The conventional cost model ranks candidates by their predicted time for a common 20-step optimizer window, or the remaining work if shorter, including any required checkpoint, migration, or restart. This local estimate guides configuration selection, while cluster-wide JCT is measured separately.

\subsection{Constraint-Preserving Decision Compiler}
\label{subsec:decision_compiler}

A decision compiler must reduce the scheduling space
without prematurely discarding promising configurations
under incomplete performance knowledge.
We design a \emph{constraint-preserving decision compiler}
that exploits configuration dependencies to prune
infeasible choices, preserves diverse legal alternatives,
and exposes performance-critical differences in a
bounded decision request.

\noindent\textbf{First, order choices by dependencies and constraints.}
The compiler uses the scheduling intermediate representation
(IR) to determine the binding order of configuration variables.
Each variable has a generator that declares which other
variables it reads. If the generator of $Y$ reads $X$,
the compiler binds $X$ before $Y$.
Each hard constraint specifies the variables needed to
check it. For example, the batch constraint depends on
data-parallel degree, microbatch size, and accumulation
count, but does not determine their binding order.

The compiler collapses strongly connected components
in the generator-dependency graph into joint binding
blocks and evaluates their finite tuples against all
member generators. A block becomes ready when all its
external inputs are bound. Among ready blocks, the compiler
selects the one involved in the most unresolved constraints,
breaking ties by IR order. This dependency-aware ordering
exposes constraint violations early, preserving the
limited search budget for feasible configurations.

\noindent\textbf{Second, prune infeasible candidates early.}
The compiler builds configurations incrementally, checking
only constraints affected by new bindings or reduced
variable domains. It propagates constraint-implied
restrictions until no further values can be removed.
Constraints with unbound inputs remain unresolved
rather than causing premature rejection.

\begin{figure}
    \centering
    \includegraphics[width=\linewidth]{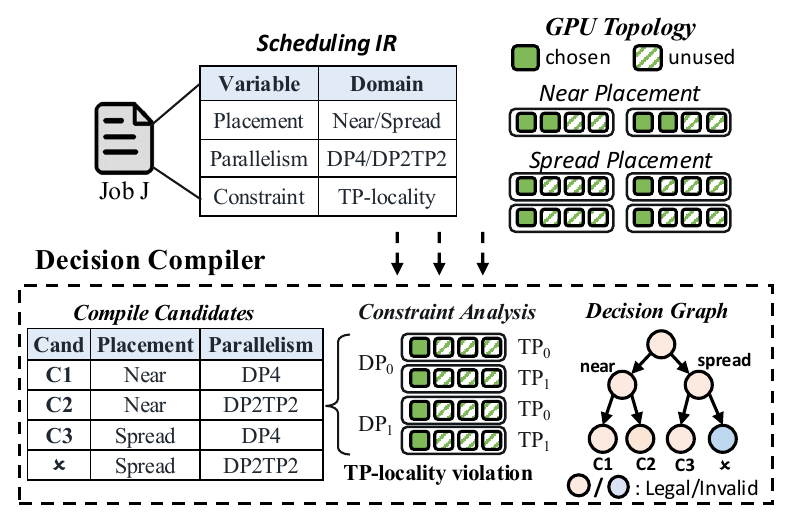}
    \caption{Constraint-preserving decision compilation.
    The compiler combines the scheduling IR with GPU topology
    to generate candidate configurations, check hard constraints,
    and prune infeasible choices.}
    \label{fig:decitrain_compiler}
\end{figure}

Figure~\ref{fig:decitrain_compiler} illustrates this process.
For job $J$, each tensor-parallel (TP) group must fit within
one node. The Near placement supports both DP4 (C1) and
DP2TP2 (C2), while Spread supports only DP4 (C3).
Since Spread assigns one GPU per node, the compiler
rejects Spread/DP2TP2 before binding the microbatch size.
Unlike hard constraints, uncertain performance estimates
guide search priority rather than feasibility pruning,
allowing Jev to reconsider configurations that the
local cost model may underestimate.

For priority estimation, unbound variables temporarily
take incumbent values when admissible, or the first
admissible values otherwise.
The local cost model combines profiled computation and
collective communication costs, estimating unprofiled
configurations from device throughput and link bandwidth.
The fast choice $F$ minimizes predicted execution time
among feasible candidates evaluated by the conventional
selector. Candidates without a valid provisional completion
receive the lowest priority but still consume search trials.
The search is bounded by the number of children per
candidate, total graph vertices, trials, and elapsed time.
Rejected tuples also count toward the trial budget.
Consequently, budget exhaustion may leave faster
configurations unexplored.
Only complete configurations satisfying host allocation,
backend support, batch size, memory, and locality
constraints receive IDs.
If no valid configuration is found, control returns to
the host. A singleton proceeds directly to dispatch
verification without invoking Jev.

\noindent\textbf{Third, compile surviving candidates into one request.}
Rather than summarizing the entire cluster state, the
compiler encodes the information needed to distinguish
legal configurations. Shared requirements appear once,
while candidate-specific differences, such as rank-group
link classes, communication times, and memory headroom,
are attached to their respective candidates.
Missing measurements are marked as \texttt{UNKNOWN}.
Different rank mappings receive distinct candidate IDs,
even when using the same GPUs.
Complete configurations and physical device identifiers
remain local to the compiler.

To avoid over-reliance on uncertain cost estimates,
the request retains the fast choice $F$ and the cheapest
candidate from each unrepresented placement branch,
then fills the remaining slots in predicted-cost order,
up to $K$ IDs.
This branch coverage preserves opportunities for Jev
to identify promising alternatives beyond the predicted
top-$K$.
If the request exceeds the byte limit, the compiler
removes redundant derived fields before dropping
lower-priority candidates.
The orchestrator sends one \emph{Choice} request only
when at least two candidate IDs fit.
Otherwise, $F$ proceeds directly to dispatch verification.
Supplementary Material~A shows an example request,
and Supplementary Material~B lists the search budgets.

\subsection{Uncertainty-Aware Decision Orchestration}
\label{subsec:adaptive_orchestration}

To benefit from Jev without introducing unnecessary inference
overhead or harmful configuration changes, we design an
\emph{uncertainty-aware decision orchestrator} with two gates.
The invocation gate decides whether a model call
is worthwhile, while the acceptance gate decides
whether its recommendation should replace the
conventional choice.
Both gates evaluate execution savings over a common
fixed-work horizon, including configuration transition
costs but excluding model-call latency. This horizon
serves as a local proxy for configuration quality
rather than a full-job or global JCT objective.
\begin{figure}[t]
  \centering
  \includegraphics[width=\columnwidth]{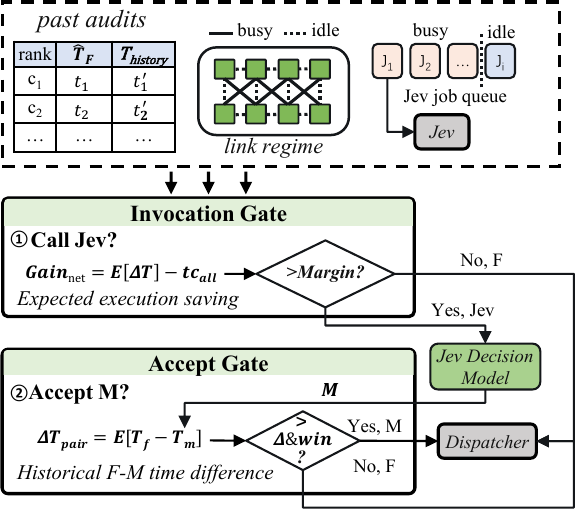}
  \caption{Uncertainty-aware decision orchestration.
  \textcircled{1} The invocation gate uses past audits,
  link conditions, and Jev service load to decide whether
  to invoke the model.
  \textcircled{2} The acceptance gate uses historical
  paired measurements to decide whether to adopt the
  returned candidate $M$ or retain $F$. The gates use policy savings and calibrated paired
savings, respectively.}
  \label{fig:decitrain_orchestration}
\end{figure}

\noindent\textcircled{1}~\emph{Invocation gate.}
Before calling Jev, the invocation gate estimates whether
model assistance can save more time than it costs.
It consults past audits under comparable conditions,
considering the link regime, candidate-profile freshness,
the gap between the two best predicted times relative to
their timing variation, and Jev service load.
For each audit, it estimates the execution time saved under
the current acceptance rule and subtracts Jev's blocking time.
An agreement, rejection, or timeout saves no execution time
but still incurs the call overhead, while a harmful override
contributes negative savings.

The gate invokes Jev only when the mean net saving
exceeds $\beta$ standard errors ($\beta=1$), at least
five evaluable attempts support the estimate, and the
call fits within the scheduling slack and a 2\,s deadline.
With insufficient compatible evidence, the gate retains $F$.

\noindent\textcircled{2}~\emph{Acceptance gate.}
After receiving Jev's recommendation $M$, the acceptance
gate determines whether it is worth replacing $F$.
Since the invocation cost has already been incurred,
the gate focuses on the expected benefit of the proposed change.
It consults matched audits of the same directed configuration
change, such as dropping tensor parallelism while keeping
the same placement.
For each pair, the gain residual is
$r_i=(T_{F,i}-T_{M,i})-\widehat{\Delta T}_i$.
The gate corrects the current predicted saving
$\widehat{\Delta T}$ using compatible historical residuals:
\begin{equation}
    L_{\mathrm{save}}=\widehat{\Delta T}
    +\bar{r}-\beta_{\mathrm{acc}}\mathrm{SE}(r),
\end{equation}
where $\beta_{\mathrm{acc}}=1$, and $\mathrm{SE}(r)$
is the standard error of the mean residual.

The gate accepts $M$ only when $L_{\mathrm{save}}>1$\,s
and the 10th percentile of
$\mathrm{Beta}(w+1,n-w+1)$ exceeds 0.60,
where $w$ of $n$ matched pairs save more than 1\,s.
Otherwise, or with insufficient or stale evidence,
it retains $F$.

\noindent\textbf{Running example.}
Suppose the predicted execution times over 20 optimizer
steps for C2, C1, and C3 are 96, 99, and 118 s,
respectively.
The conventional choice is therefore C2. Although C1 and C2 use the same
Near placement, C2 places a tensor-parallel collective
on PCIe, while C1 avoids this communication.
Jev may recognize this difference through its pretrained
parallelism knowledge and recommend C1, even when few
paired measurements are available.

However, the invocation gate calls Jev only when past audits
under comparable conditions justify the inference cost.
If an environment shift invalidates this evidence, DeciTrain
retains C2 until sufficient new audits become available.
Even when Jev recommends C1, the acceptance gate requires
historical measurements of this specific configuration
change to justify overcoming C1's predicted 3\,s disadvantage.
Thus, model recommendations provide new alternatives,
but measured evidence determines whether they are adopted.

\subsection{Paired Feedback Calibration}
\label{subsec:feedback_calibration}

To keep performance estimates and model-assisted decisions
grounded in actual execution outcomes, we design a
\emph{paired feedback calibrator}.
It uses live measurements to correct performance forecasts
and matched replays to calibrate both decision gates.

\begin{figure}[t]
  \centering
  \includegraphics[width=\columnwidth]{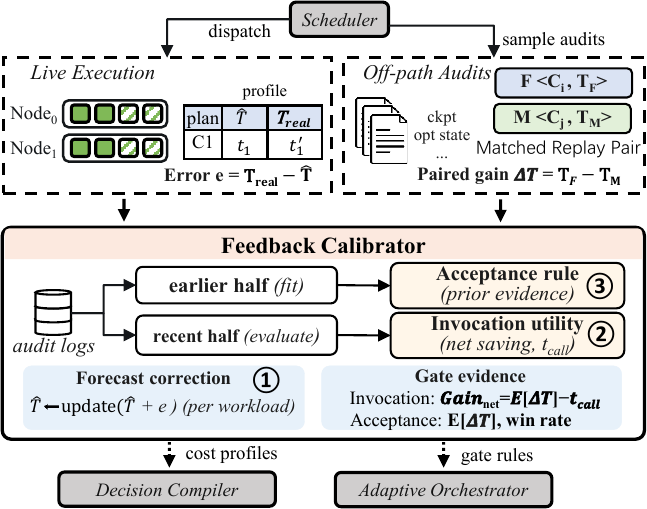}
  \caption{Paired feedback calibration.
  \textcircled{1} Live execution measurements correct
  per-workload performance forecasts.
  \textcircled{2} Matched replays estimate the net utility
  of invoking Jev.
  \textcircled{3} Paired outcomes calibrate the acceptance
  rule using expected savings and win rate.
  Updated forecasts feed the decision compiler, while
  gate evidence feeds the adaptive orchestrator. In the invocation path, $\Delta T$ denotes savings
under the frozen acceptance rule.}
  \label{fig:decitrain_feedback}
\end{figure}

\textcircled{1}~\emph{Correct performance forecasts.}
For each executed configuration, DeciTrain records its
predicted time $\hat{T}$ and actual time $T_{\text{real}}$.
The mean recent residual $e=T_{\mathrm{real}}-\hat{T}$
corrects subsequent forecasts for the corresponding
workload, configuration, and resource regime.
Recent timing variation provides the uncertainty estimates
used by the invocation gate.
The updated forecasts improve subsequent candidate ranking.

\textcircled{2}~\emph{Calibrate invocation utility.}
DeciTrain samples eligible decisions before routing,
reusing live Jev replies or issuing asynchronous shadow
calls when the invocation gate remains closed.
For distinct choices, matched off-path replays execute
$F$ and $M$ in randomized order from the same checkpoint,
optimizer state, and input sequence.
Both arms preserve the GPU and link classes and match
background median and P95 link utilization within ten
percentage points of link capacity.
Audits are deferred when matching resources or replay budgets are unavailable and invalidated when matching fails.
Agreements and timeouts remain evaluable without paired
replays. Missing replay outcomes may bias evidence toward
easier-to-match conditions.

Each matched pair measures the fixed-work saving
$\Delta T=T_F-T_M$, including transition costs.
Under the frozen acceptance rule, the policy saving
$g$ equals $\Delta T$ for accepted overrides and zero
for agreements, rejections, or timeouts.
Harmful overrides yield negative savings.
The mean and standard error of per-attempt net savings
$g-t_{\mathrm{call}}$ guide subsequent model invocation.

\textcircled{3}~\emph{Calibrate acceptance evidence.}
The calibrator groups paired measurements by directed
configuration changes, such as dropping tensor parallelism
while retaining the same placement.
Measured savings and win rates determine whether a proposed
change is sufficiently beneficial and reliable.
To avoid optimistic utility estimates, earlier completed
pairs fit the acceptance rule, while temporally disjoint later attempts estimate invocation utility under that frozen rule.
Updates use only evidence available before the cutoff
and take effect in the next scheduling epoch.

Both gates start without historical evidence and retain
$F$ until sufficient support is established.
Changes in resource availability, link regimes, or workload
characteristics trigger selective invalidation of affected
evidence while preserving compatible records. DeciTrain
samples 8\% of eligible decisions under stable conditions
and up to 25\% after such changes.
Invocation requires five evaluable attempts and acceptance
requires five completed pairs. When evidence is sparse,
pooling across job sizes and GPU budgets preserves the
fixed-work horizon and link regime, additionally matching
profile coverage and ambiguity for invocation, and the
directed configuration change for acceptance.
Call costs are conditioned on service load.
Pooling uses absolute time savings as a fallback heuristic,
assuming comparable gain distributions within compatible
contexts (Supplementary Material B).

\section{Implementation}
\label{sec:implementation}

DeciTrain implements a Python 3.12 control plane
(43.6K non-blank lines across 221 modules), separating
cluster management, external model services, and training
workers.

\noindent\textbf{Compiler and model interface.}
The controller combines Ray resource inventory~\cite{ray2018} with
device telemetry and maintains snapshot-bound candidate
mappings. Default limits are 16 candidate IDs, 34 graph
vertices, and a 32\,KB request. Jev (\texttt{jev-1.14.0}) receives opaque IDs
and candidate features, while physical identifiers remain
local. Late replies and unknown IDs are discarded.

\noindent\textbf{Dispatch and execution.}
The controller revalidates resource, job, and policy versions
before atomically reserving devices. Devices remain quarantined
until worker exit; failed reservations return control to the host. Ray launches
PyTorch/NCCL workers supporting DP, FSDP, and configurable
microbatching, with gradient accumulation preserving the
global batch. The compiler also represents TP, PP, and
ZeRO, while physical evaluation focuses on DP and FSDP
(Supplementary Material E).

\section{Evaluation}
\label{sec:evaluation}

Section~\ref{sec:general_results} compares end-to-end scheduling performance.
Section~\ref{sec:ablation_mechanisms} isolates the compiler, model, gates,
and feedback under a common host. Section~\ref{sec:overhead_sensitivity}
examines their costs, parameter sensitivity, and scaling.

\subsection{Experimental Setup}
\label{subsec:experimental_setup}

\noindent\textbf{Cluster and training jobs.}
Our testbed has eight nodes and 16 GPUs (Table~\ref{tab:decitrain_cluster}).
Inter-node Ethernet paths range from 1 to 15\,Gb/s. Measured intra-node
rates range from 4 to 9\,GB/s on PCIe and reach 150\,GB/s on NVLink.
We use \texttt{nvidia-smi}, \texttt{iperf3} and \texttt{nccl-tests} to
characterize the devices and communication paths.

\begin{table}[t]
  \centering
  \caption{Physical testbed. Nodes in each row have the same configuration.}
  \label{tab:decitrain_cluster}
  \small
  \setlength{\tabcolsep}{4pt}
  \begin{tabular}{@{}lcccl@{}}
    \toprule
    Role & Nodes & GPUs/node & GPU & Link \\
    \midrule
    Head   & 1 & 4 & A800 80G & NVLink \\
    Worker & 2 & 2 & A100 40G & PCIe 4.0 \\
    Worker & 2 & 1 & A100 40G & Single GPU \\
    Worker & 1 & 2 & H800 80G & NVLink \\
    Worker & 2 & 2 & A100 80G& PCIe 4.0 \\
    \bottomrule
  \end{tabular}
\end{table}

The core jobs train Qwen2.5-0.5B and Qwen2.5-1.5B with AdamW.
The dynamic mix also includes 3B--7B jobs where memory and backend
support permit. We fix the sequence length at 512 and the effective
global batch at 64. Placement, parallelism (DP or FSDP), and microbatch
size (1, 2, or 4) can vary. Gradient accumulation preserves the global batch.

In each fixed-work comparison, alternatives start from the same job state
and use the same GPU count, precision, and number of useful optimizer steps.
Both gates compare execution times over 20 steps after warm-up, or the
remaining steps for shorter jobs. These times include transition costs.
A dispatched configuration stays in effect beyond this horizon if the
job continues and the host does not replan.

\noindent\textbf{Workloads and shifts.}
Each DeciWorkload (DW) trace contains 45 training jobs of 40--160
optimizer steps, with Poisson arrivals averaging 10\,s apart.
\emph{DW-Compute} emphasizes 0.5B jobs on 1--2 GPUs.
\emph{DW-Communication} emphasizes cross-node 1.5B jobs.
\emph{DW-Dynamic} mixes 0.5B--7B jobs requesting 1--8 GPUs under
bursty arrivals.

We test stable conditions and three individual shifts. We throttle links
on the active NCCL route, increase the share of communication-heavy jobs,
or reserve GPUs for competing work. The combined shift applies all three.
All schedulers receive the same arrivals, resource events, and hard
constraints for each of five paired seeds. For key differences, we
report 95\% paired $t$-confidence intervals.

\noindent\textbf{Metrics.}
Job completion time (JCT) runs from a job's arrival to its completion.
For each trace, we report mean and P95 JCT, makespan (time to finish
the trace), and workload GPU-hours. A per-decision regret of 10\% means the selected plan took 10\% longer
than the fastest measured legal alternative for the same work, GPU budget,
and runtime conditions. Independent runs held out from calibration provide
the reference timings (Supplementary Material F).
We report profiling and replay in GPU-hours and decision-service costs
in dollars per 1,000 decisions. Each round in a recovery plot
corresponds to one arrival epoch and can include several decisions.

\noindent\textbf{Calibration accounting.}
The main comparisons separate calibration from workload
execution. Off-path audits run serially on eight
dedicated GPUs with two additional background-load GPUs.
Replay slots match candidate GPU and link classes.
Only prior evidence is exposed to the scheduler, and
profiling and replay costs are reported separately
(Table~\ref{tab:e1_cost_metrics}).
In a separate experiment, training, profiling, and replay share the
same 16 GPUs, so jobs experience contention from calibration
(Table~\ref{tab:online_calibration_cost}).

\noindent\textbf{Simulation.}
Our trace-driven simulator replays workloads using measured
configuration performance profiles, rejecting configurations
outside the profiled domain. Across four 16-GPU workload
summaries, simulated mean JCT differs from measurements
by less than 5\% (3.78\% on average, 4.61\% maximum).
Results at 32--128 GPUs are trace-driven projections.
Supplementary Material C details the simulator and its validation.

\subsection{Baselines}
\label{subsec:baselines}

\noindent\textbf{End-to-end schedulers.}
SpiderFlow~\cite{spiderflow2026} searches topology-aware placement and
parallelism choices. Sia~\cite{sia2023} uses heterogeneity-aware goodput
optimization and online profiling. RLTune-adapted~\cite{rltune2025}
adapts an RL priority policy and resource mapper to GPU training.
These three schedulers retain their job-prioritization, GPU-allocation,
and replanning policies within the supported action space.

DeciTrain's host prioritizes jobs by shortest remaining work first
(SRWF), limits each requested GPU budget to available capacity, and
uses conservative backfilling with device-interval reservations.
Direct-LLM and Direct-Jev share this host. On every decision, they
pass raw descriptions of legal alternatives to Qwen3-8B and Jev,
respectively. Direct-Jev uses the same service as DeciTrain.
Supplementary Material D details the baseline adaptations.

\noindent\textbf{Mechanism controls.}
All controls share DeciTrain's host and dispatch checks. We denote the
conventional choice by $F$ and the model recommendation by $M$.

\noindent\emph{Compiler.} We compare raw snapshots, generic summaries,
heuristic top-$K$ filtering, and compiled choices with the same model
and legality checks. We also vary search and encoding separately
(Section~\ref{sec:ablation_mechanisms}).

\noindent\emph{Model.} Structured-LLM runs Qwen3-8B with vLLM on a
dedicated A100 40G GPU, with thinking disabled and JSON Schema decoding
restricted to the issued IDs. The model-only comparison gives Jev and
Structured-LLM identical compiled choices and bypasses both gates.
The full-system variant, DeciTrain-LLM, replaces Jev with Structured-LLM
and independently calibrates both gates under the same audit budget and
sampling rules.

\noindent\emph{Orchestration.} With compilation and calibration fixed,
Always-Fast never calls Jev, Always-Jev calls it on every decision and
adopts every valid reply, and Difficulty-Based uses a static difficulty
trigger. Invocation-Only uses DeciTrain's invocation rule and adopts every
valid reply.

\noindent\emph{Calibration.} No-Feedback freezes both initial profiles
and gate tables. Performance-Only updates timing profiles and invalidates
stale gate entries without collecting new gate evidence. Reliability-Only
updates gate tables from matched
audits while keeping profiles fixed. Full Calibration updates both.
Selected-only replaces paired replay with the executed arm's live time
and the unexecuted arm's forecast frozen before dispatch.

\noindent\emph{Local rankers.} Online-XGB-LTR refits each epoch on
completed pairs. Residual-Ranker uses paired feedback to correct predicted
gains and applies DeciTrain's acceptance criteria.
Table~\ref{tab:decision_utility} compares configuration selection under
common host policies, candidate spaces, and calibration budgets.

\subsection{End-to-End Scheduling Results}
\label{sec:general_results}

\begin{figure}[t]
  \centering
  \includegraphics[width=\columnwidth]{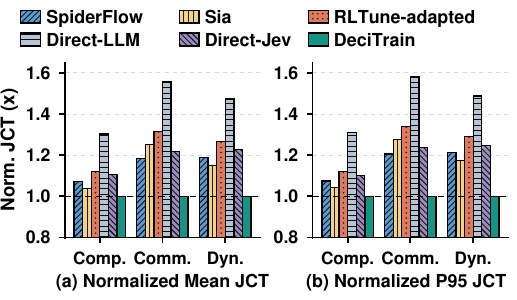}
  \caption{Physical-cluster JCT on compute, communication and dynamic
  traces. Each panel normalizes results to DeciTrain on the same trace
  (lower is better).}
  \label{fig:general_jct}
\end{figure}

\noindent\textbf{Workload mixes.}
The gap to the closest baseline is smallest on \emph{DW-Compute}, where
small jobs often fit on local devices. Sia and SpiderFlow average 1.04
and 1.07 times DeciTrain's mean JCT (Figure~\ref{fig:general_jct}).
On \emph{DW-Communication}, which emphasizes cross-node jobs, DeciTrain reduces
mean JCT by 15.5\% relative to SpiderFlow, the strongest baseline on this
trace, and by 35.7\% relative to Direct-LLM.

On stable \emph{DW-Dynamic}, DeciTrain's mean JCT is 186.4\,s,
a reduction of 13.0\% relative to Sia (214.2\,s), 16.0\% relative to
SpiderFlow (221.8\,s), and 32.1\% relative to Direct-LLM (274.5\,s).
P95 JCT also falls, from 462.5\,s with Sia to 394.0\,s with DeciTrain.
DeciTrain finishes the trace in 612\,s using 2.34 workload GPU-hours,
compared with 684.5\,s and 2.56 GPU-hours for Sia (Supplementary Material D).

\begin{figure}[t]
  \centering
  \includegraphics[width=\columnwidth]{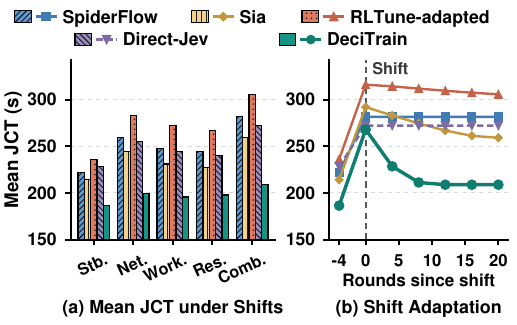}
  \caption{Mean JCT on \emph{DW-Dynamic}. (a) Stable conditions and
  four shifts. (b) Queue-level mean JCT by arrival epoch, with the
  combined shift at epoch~0.}
  \label{fig:env_shifts}
\end{figure}

\noindent\textbf{Environment shifts.}
Across the full \emph{DW-Dynamic} trace, the combined shift raises
DeciTrain's mean JCT from 186.4 to 208.8\,s (12.0\%).
Under the same shift, Sia averages 259.1\,s, Direct-Jev 272.1\,s,
SpiderFlow 281.5\,s, and RLTune-adapted 305.7\,s
(Figure~\ref{fig:env_shifts}(a)).
Figure~\ref{fig:env_shifts}(b) shows recovery by arrival epoch.
DeciTrain starts near 268\,s just after the shift, falls to about
211\,s by epoch~8, and reaches about 209\,s by epoch~12.
Sia approaches 259\,s by epoch~20.

\subsection{Ablation and Mechanism Analysis}
\label{sec:ablation_mechanisms}

\begin{figure}[t]
  \centering
  \includegraphics[width=\columnwidth]{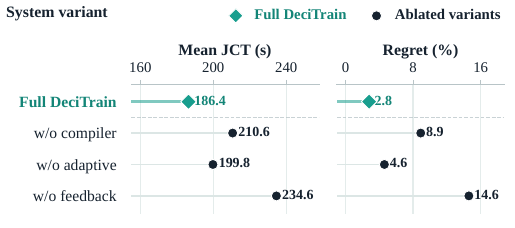}
  \caption{Whole-system ablation on stable \emph{DW-Dynamic}. Each row
  reports mean JCT and fixed-work scheduling regret for one configuration.}
  \label{fig:ablation}
\end{figure}

\noindent\textbf{Whole-system ablation.}
Figure~\ref{fig:ablation} shows that all three mechanisms improve JCT and regret. Freezing feedback causes the largest JCT increase (25.9\%), followed by replacing the compiler
with heuristic top-$K$ filtering (13.0\%) and always adopting valid Jev replies (7.2\%).

\begin{figure}[!t]
  \centering
  \includegraphics[width=\columnwidth]{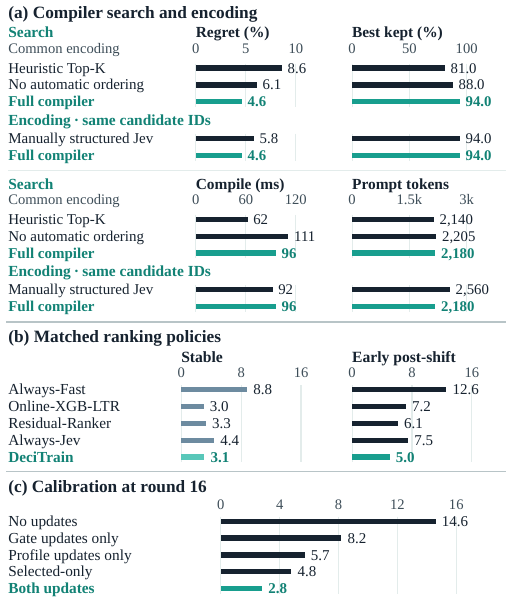}
  \caption{(a) Compiler ablations on 200 snapshots with 16 legal
  reference bindings each and at most eight offered IDs. Regret and
  best-candidate retention use all 16. Compile time includes
  serialization and excludes Jev. The same Full run appears in both
  blocks. Panels (b) and (c) report fixed-work regret (\%) for five
  policies before and after a shift and for feedback controls at round
  16, respectively.}
  \label{fig:mechanisms}
\end{figure}

\noindent\textbf{What does the decision compiler contribute?}
On the 16-candidate benchmark of Figure~\ref{fig:moti_decision}(a),
raw inputs and generic summaries use 9,180 and 1,820 tokens and yield
15.8\% and 13.4\% regret, respectively. Heuristic top-$K$ retains the
fastest measured candidate on 78.5\% of decisions and yields 8.9\%
regret. The compiler retains it on 97.5\% of decisions and yields 3.2\%
regret with 3,524 tokens. Mean decision latency, including the model call,
is 1,207\,ms with the compiler and 1,281\,ms with raw input.

These comparisons vary both which candidates reach the model and how
they are described. Figure~\ref{fig:mechanisms}(a) varies one factor at
a time on 200 snapshots (40 per seed). Each policy may offer up to eight
of 16 legal fixed-work candidates under the same trial, time, graph, and
payload limits. Independent timings for all 16 candidates provide the
held-out reference (Supplementary Materials B and G).
\emph{Search.} Holding the encoding fixed, automatic ordering retains
the fastest candidate 6.0 percentage points (pp) more often and reduces
compilation time by 13.5\% relative to a hand-written, dependency-safe
block order.
\emph{Encoding.} Holding the shortlist and its facts fixed, the
compiler's encoding reduces regret by 1.2\,pp relative to a manually
structured description of each candidate (95\% CI, [0.6, 1.8]\,pp).

\noindent\textbf{Does the model matter for a fixed shortlist?}
On the same 200 snapshots, Jev and Structured-LLM receive identical
compiled features and candidate order, with both gates bypassed. A 2\,s timeout or an
invalid reply triggers fallback to $F$. Mean regret is 4.8\% for
Structured-LLM and 4.6\% for Jev. Mean and P95 decision latencies are
1,450 and 1,940\,ms for Structured-LLM, compared with 1,060 and
1,390\,ms for Jev. Jev lowers mean latency by 26.9\% and falls back
on 0.5\% of snapshots, compared with 2.0\% for Structured-LLM.
These times reflect both the model and its serving setup. Jev uses a
hosted service, and Structured-LLM runs locally on a dedicated A100
with vLLM (Supplementary Material G).

\noindent\textbf{When should the model change the fast choice?}
Always-Fast and Always-Jev incur 9.4\% and 4.6\% regret on
DW-Dynamic. Difficulty-Based invokes Jev on 44\% of decisions and
incurs 5.4\% regret. Invocation-Only and DeciTrain both invoke Jev on
31\% of decisions. Adding the acceptance gate reduces regret from
4.1\% to 2.8\%, while mean decision latency changes from 482 to
483.5\,ms. DeciTrain invokes Jev on 8\%, 44\%, and 60\% of
Easy, Ambiguous, and Shifted decisions, respectively. Regret in those
regimes is 2.0\%, 3.2\%, and 3.9\% for DeciTrain, compared with
2.8\%, 4.8\%, and 8.3\% for Always-Jev (Supplementary Material D).

\begin{table}[t]
    \centering
    \footnotesize
    \setlength{\tabcolsep}{3pt}
    \begin{tabular}{lrrrrr}
        \toprule
        & \multicolumn{1}{c}{Stable}
        & \multicolumn{4}{c}{Early post-shift} \\
        \cmidrule(lr){2-2}
        \cmidrule(lr){3-6}
        Policy
        & \shortstack{JCT\\(s)}
        & \shortstack{JCT\\(s)}
        & \shortstack{Prop.\\regret (\%)}
        & \shortstack{Update\\(CPU-s)}
        & \shortstack{Latency\\(ms)} \\
        \midrule
        Always-Fast     & 211.3 & 261.3 & 14.2 & 0    & 158 \\
        Online-XGB-LTR  & \textbf{185.8} & 236.4 & 8.0 & 1.90 & 164 \\
        Residual-Ranker & 189.3 & 226.7 & 7.2 & 0.12 & 161 \\
        Always-Jev      & 199.8 & 241.0 & \textbf{6.3} & 0 & 1,206 \\
        DeciTrain-LLM& 188.5 & 221.0 & 6.5 & 0.16 & 660 \\
        DeciTrain       & 186.4 & \textbf{216.2}
                        & \textbf{6.3} & 0.16 & 548 \\
        \bottomrule
    \end{tabular}
    \caption{Matched comparison under common candidate features and audit budgets.
    DeciTrain-LLM replaces Jev with Structured-LLM.
    Proposal regret is measured before acceptance on
    the same low-coverage decisions.
    Post-shift JCT and decision latency cover epochs 1--8.
    Update cost excludes common profiling.}
    \label{tab:decision_utility}
\end{table}

\noindent\textbf{Can a local ranker recover the same gains?}
%Across five paired seeds, all policies share candidate features, initial profiles, audit budgets, and host rules. Local rankers learn from shared chronological audits favoring Jev's proposals. Compatible prior pairs cover 65.0%, 68.0%, and 70.0\% of non-F proposals from Online-XGB-LTR, Residual-Ranker, and Jev, respectively. This comparison isolates ranking under shared evidence rather than policy-specific exploration (Supplementary Material G).
Across five paired seeds, all policies share candidate
features, initial profiles, audit budgets, and host rules.
Shared chronological audits favor Jev's proposals, with
prior-pair coverage of 65.0\%, 68.0\%, and 70.0\% for
Online-XGB-LTR, Residual-Ranker, and Jev, respectively
(Supplementary Material G).
%\emph{Decision quality.} Under stable conditions, the local rankers achieve decision regret comparable to DeciTrain's (Figure~\ref{fig:mechanisms}(b)). In epochs 1--8 after the combined shift, regret is 5.0\% for DeciTrain, 7.2\% for Online-XGB-LTR, and 6.1\% for Residual-Ranker. To isolate proposal quality before acceptance, we compare all three on the same decisions where the invocation gate opens and current profile coverage is below 50\%. On this subset, Jev's proposal regret is 6.3\%, compared with 8.0\% for Online-XGB-LTR and 7.2\% for Residual-Ranker (Table~\ref{tab:decision_utility}).

\emph{Decision quality.}
Local rankers perform comparably under stable conditions,
but incur higher post-shift regret (Figure~\ref{fig:mechanisms}(b)).
On identical low-coverage decisions (profile coverage
below 50\%) where the invocation gate opens, Jev achieves
6.3\% proposal regret versus 8.0\% for Online-XGB-LTR
and 7.2\% for Residual-Ranker before acceptance (Table~\ref{tab:decision_utility}).

%\emph{Queue performance.} Each policy runs its own queue under the same arrivals, resource events, and host rules, paying its own decision latency. Under stable conditions, mean JCT is 186.4\,s for DeciTrain and 185.8\,s for Online-XGB-LTR, the best local ranker. In epochs 1--8 after the shift, DeciTrain reduces mean JCT by 8.5\% relative to Online-XGB-LTR and 4.6\% relative to Residual-Ranker (95\% CIs for the time saved, [14.0, 26.4] and [5.5, 15.5]\,s). Always-Jev has the same 6.3\% proposal regret as DeciTrain on the low-coverage subset, yet its mean JCT reaches 241.0\,s, compared with 216.2s for DeciTrain.

\emph{Queue performance.}
Each policy runs its own queue under identical arrivals,
resource events, and host rules, paying its decision
latency. DeciTrain matches the best stable ranker and
reduces post-shift JCT by 8.5\% and 4.6\% over
Online-XGB-LTR and Residual-Ranker, respectively
(paired 95\% CIs: $[14.0,26.4]$ and $[5.5,15.5]$\,s).
Despite identical proposal regret, Always-Jev incurs
higher JCT than DeciTrain (Table~\ref{tab:decision_utility}). 
Under equal-budget policy-specific auditing, 
post-shift JCTs for the two local rankers are
231.4 and 224.1 s, respectively.

DeciTrain-LLM also outperforms both local rankers
(221.0 s mean JCT), invoking its model on 38.9\% of decisions
versus 37.2\% for DeciTrain. Jev reduces decision latency by
112 ms (17.0\%), with similar proposal regret (0.2 pp lower)
and a 4.8 s (2.2\%) lower mean JCT (paired 95\% CIs:
$[94,130]$ ms, $[-0.3,0.7]$ pp, and $[1.8,7.8]$ s,
respectively). 
%DeciTrain improves scheduling with either model, while Jev further reduces latency in our experiments.
These results separate the architectural contribution
from the backend choice: compilation and calibrated
orchestration benefit both models, while Jev further
reduces decision latency in our deployment.
\begin{table}[t]
\centering
\footnotesize
\setlength{\tabcolsep}{2pt}
\begin{tabular*}{\columnwidth}{@{\extracolsep{\fill}}lrrrrrr@{}}
\toprule
System & Decision & API & \multicolumn{2}{c}{Profiling}
                       & \multicolumn{2}{c}{Matched replay} \\
\cmidrule(lr){4-5}\cmidrule(l){6-7}
 & (ms) & (\$/1K) & Stable & Shift & Stable & Shift \\
\midrule
DeciTrain & 483.5 & $\leq$0.058 & 0.18 & 0.29 & 0.061 & 0.164 \\
Sia & 278.0 & 0 & 0.42 & 1.18 & 0 & 0 \\
SpiderFlow & 192.0 & 0 & 0.38 & 1.12 & 0 & 0 \\
Direct-Jev & 1,280.5 & 0.386 & 0 & 0 & 0 & 0 \\
RLTune-adapted & 44.0 & 0 & 0.25 & 0.25 & --- & --- \\
Direct-LLM & 6,420.0 & 6.800 & 0 & 0 & 0 & 0 \\
\bottomrule
\end{tabular*}
\caption{Mean decision latency, estimated API cost per 1,000 decisions,
and GPU-hours for profiling and matched replay on \emph{DW-Dynamic}.
Shift denotes the full combined-shift queue. Dashes denote omitted
entries.}
\label{tab:e1_cost_metrics}
\end{table}

\noindent\textbf{Which feedback helps after a shift?}
By round 16, updating only performance profiles yields 4.5\% step-time
prediction error and 5.7\% decision regret. Updating only the gates
yields 21.4\% error and 8.2\% regret. Updating both yields 4.2\% error
and 2.8\% regret (Figure~\ref{fig:mechanisms}(c)). Selected-only uses the
same sampled decisions, shadow replies, call costs, and update
schedule as Full. It avoids paired replay by substituting the
pre-dispatch forecast for the unexecuted arm's time, so forecast errors
after a shift can affect estimated savings (Supplementary Material G).

\noindent\textbf{Is matched replay faithful under contention?}
We select 40 distinct $F$/$M$ pairs on the physical cluster before
inspecting outcomes. For each pair, three runs from the same checkpoint
provide a reference saving while another job contends for the shared
path. We compare this reference with a single replay under idle conditions and with
the pre-decision load reproduced.
Matching the load raises ranking agreement from 72.5\% to 90.0\% and
reduces execution gain error from 5.4\% to 2.1\%.
We then fit an acceptance rule on each kind of replay and evaluate both
on the same held-out proposals. With idle replay, 4 of 15 accepted
overrides are incorrect (26.7\%). With matched load, 1 of 14 is
incorrect (7.1\%) (Figure~\ref{fig:moti_decision}(c) and Supplementary Material G).

\subsection{System Overhead and Sensitivity Analysis}
\label{sec:overhead_sensitivity}

%noindent\textbf{Time on the dispatch path.}
%On \emph{DW-Dynamic}, the fast path takes 157\,ms on average, including 115ms for compilation. The full policy adds a 1.5ms invocation check to every decision. On the 31\% of decisions that invoke Jev, the call takes another 1,044\,ms and the acceptance check takes 4.5\,ms. Mean decision latency is therefore 483.5\,ms, or 326.5\,ms above \emph{Always-Fast}. The median is 162\,ms, but model calls raise P95 latency to 1,238\,ms. A call delays the current dispatch while ongoing training continues. JCT includes dispatch delay, queueing, and execution. Feedback updates run asynchronously after dispatch and take 3.4\,ms on average (Supplementary Material H).

\noindent\textbf{Time on the dispatch path.}
The fast path takes 157\,ms, including 115\,ms for
compilation. Invocation checking adds 1.5\,ms per
decision; the 31\% of decisions invoking Jev incur
another 1,044\,ms for inference and 4.5\,ms for
acceptance checking. Mean/median/P95 decision latency
is 483.5/162/1,238\,ms. Model calls delay dispatch
but not ongoing training. JCT includes dispatch,
queueing, and execution, while asynchronous feedback
updates take 3.4\,ms (Supplementary Material H).

%\noindent\textbf{Cost relative to baselines.}
%DeciTrain takes longer per decision than Sia and SpiderFlow (Table~\ref{tab:e1_cost_metrics}). Direct-Jev and Direct-LLM take 2.6 and 13.3 times as long as DeciTrain, respectively. On the full combined-shift queue, DeciTrain spends 0.29 GPU-hours on profiling and 0.164 on matched replay, while Sia and SpiderFlow spend 1.18 and 1.12 GPU-hours on profiling, respectively. On the stable trace, matched replay costs 0.061 GPU-hours, or 2.6\% of the 2.34 workload GPU-hours. At \$0.042 per million input tokens, live Jev calls (31\% invocation) and shadow calls under the 8\% steady-state audit rate cost at most \$0.058 per 1,000 decisions, versus \$0.386 for Direct-Jev and an estimated \$6.80 for Direct-LLM on an equivalent hosted API (Supplementary Material H).

\noindent\textbf{Cost relative to baselines.}
DeciTrain incurs higher decision latency than Sia and
SpiderFlow, but is 2.6--13.3$\times$ faster than
Direct-Jev and Direct-LLM (Table~\ref{tab:e1_cost_metrics}). Its combined-shift
profiling and replay cost totals 0.454 GPU-hours,
versus 1.18/1.12 GPU-hours for Sia/SpiderFlow profiling.
Stable replay consumes 2.6\% of workload GPU-hours.
At \$0.042 per million input tokens, live and shadow calls
cost at most \$0.058 per 1,000 stable-condition decisions
(Supplementary Material H).

\noindent\textbf{Online calibration in the shared pool.}
Table~\ref{tab:online_calibration_cost} charges training, profiling,
and replay to the same 16 GPUs, so JCT includes contention from replay.
Runs use the same arrivals, host rules, and invalidation policies.
Runs reuse a common pre-calibrated state built in
480 s (0.24 GPU-hours profiling and 0.20 calibration).
Table~\ref{tab:online_calibration_cost} measures incremental adaptation,
not cold-start performance.

Acceptance and invocation recover at epochs 3 and 4,
with the first newly supported override at epoch 5
(medians over five runs). A representative recovery trace
uses 3 retained and 2 new acceptance pairs, followed
by 5 later invocation attempts
(Supplementary Material H). Pooling compatible evidence raises joint coverage of the two
gates from 40.0\% to 65.0\%. The mean absolute error in
predicted gains on held-out data is 1.2\,s. Of 20 accepted proposals
supported only through pooling, two led to incorrect overrides.

Relative to Performance-Only, incremental gate calibration reduces mean
JCT from 226.0 to 212.4\,s, a 6.0\% reduction (95\% CI for time saved,
7.4--19.8\,s). Total GPU-hours rise by 1.3\%. Relative to Sia,
DeciTrain reduces mean JCT by 19.5\% and total GPU-hours by 23.8\%
under the same shared budget.

\begin{table}[t]
  \centering
  \footnotesize
  \setlength{\tabcolsep}{3pt}
  \begin{tabular*}{\columnwidth}{@{\extracolsep{\fill}}lrrrr@{}}
    \toprule
    & Audits & \multicolumn{2}{c}{GPU-hours} & Mean JCT \\
    \cmidrule(lr){3-4}
    Policy & Att./pairs & Replay & Total & (s) \\
    \midrule
    \multicolumn{5}{@{}l}{\emph{Stable}} \\
    DeciTrain & 8.4/3.2 & 0.061 & 2.581 & 187.6 \\
    \midrule
    \multicolumn{5}{@{}l}{\emph{Combined shift}} \\
    DeciTrain & 16.8/8.0 & 0.164 & 3.120 & 212.4 \\
    Performance-Only & 0/0 & 0 & 3.080 & 226.0 \\
    Sia & 0/0 & 0 & 4.097 & 263.8\\
    \bottomrule
  \end{tabular*}
  \caption{Shared-pool evaluation on 16 GPUs.
Att.\ counts started audits and pairs counts completed matched pairs.
Total GPU-hours include training, profiling, and replay,
excluding initialization. Results are means over five
paired seeds.}
  \label{tab:online_calibration_cost}
\end{table}

\begin{figure}[t]
  \centering
  \includegraphics[width=\columnwidth]{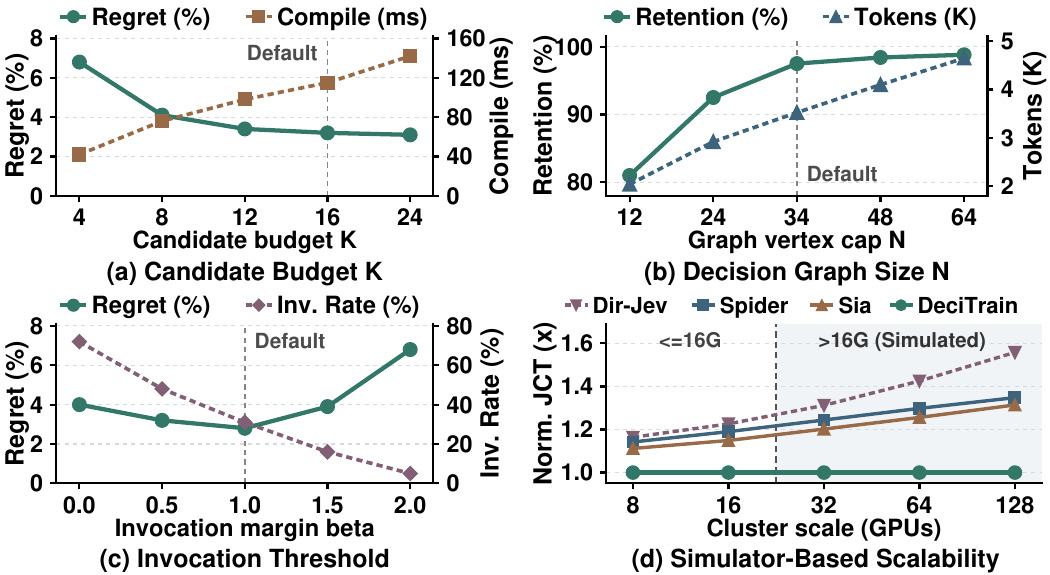}
  \caption{Sensitivity to the candidate budget, graph size and
  invocation margin (a--c), and normalized mean JCT versus cluster size
  (d). Points beyond 16 GPUs are simulated.}
  \label{fig:sensitivity}
\end{figure}

\noindent\textbf{Compiler and gate settings.}
Increasing the candidate budget from 4 to 16, with the graph limit
scaled accordingly, reduces regret from 6.8\% to 3.2\% while increasing
compilation from 42 to 115\,ms (Figure~\ref{fig:sensitivity}(a)).
Raising the budget to 24 adds 27\,ms and reduces regret by only
0.1 percentage point, to 3.1\%. Raising the graph limit from 34 to 64
vertices improves best-candidate retention from
97.5\% to 98.8\% and grows the prompt from 3,524 to 4,650 tokens
(panel~b). In the invocation-margin sweep, the default margin of one
standard error calls Jev on 31\% of decisions and gives 2.8\% regret.
With a zero margin, invocation rises to 72\% and regret to 4.0\%.
With a two-standard-error margin, invocation falls to 5\% and regret
rises to 6.8\% (panel~c).

\noindent\textbf{Larger-scale simulation.}
At 128 simulated GPUs, mean JCT relative to DeciTrain on the same
trace is $1.31\times$ for Sia, $1.35\times$ for SpiderFlow and
$1.56\times$ for Direct-Jev (Figure~\ref{fig:sensitivity}(d)).
The corresponding 16-GPU ratios are $1.15\times$, $1.19\times$
and $1.23\times$. 
%These projections depend on how the simulator reproduces communication and contention as cluster size grows. Their timing inputs are validated by the unit and workload checks in Supplementary Material C.
These projections depend on simulator fidelity under
communication and contention at scale (Supplementary
Material C).
\begin{figure}[t]
  \centering
  \includegraphics[width=\columnwidth]{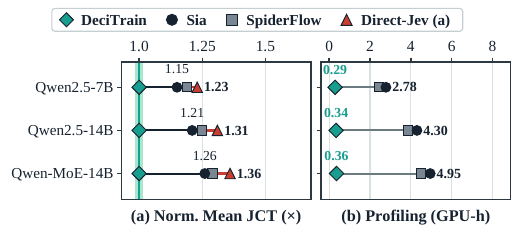}
\caption{Generalization to 7B and 14B dense models and a
mixture-of-experts model on the 16-GPU physical cluster
under the combined shift.
(a) Mean JCT normalized to DeciTrain.
(b) Post-shift profiling cost.}
  \label{fig:scalability_models}
\end{figure}

\noindent\textbf{Model-scale generalization.}
We evaluate Qwen2.5-7B, Qwen2.5-14B, and
Qwen1.5-MoE-A2.7B using FSDP with 4, 8, and 8 GPUs
per job, respectively.
Training uses BF16, AdamW, and activation checkpointing,
with placement and microbatch size (1, 2, or 4) as
scheduling choices.
With the same pretrained Jev, DeciTrain reduces mean JCT by
13.0--20.6\% under the combined shift (Figure~\ref{fig:scalability_models}(a)).
Post-shift profiling costs 0.29--0.36 GPU-hours for DeciTrain and
2.78--4.95 for Sia (panel~b).

\section{Related Work}
\label{sec:related_work}
\noindent\textbf{Cluster scheduling for deep learning.}
Production traces reveal GPU fragmentation and placement
sensitivity~\cite{jeon2019philly,weng2022mlaas}.
Gandiva exploits time-slicing and placement introspection,
Tiresias uses GPU-time-based queueing, and Themis targets
finish-time fairness~\cite{gandiva2018,tiresias2019,mahajan2020themis}.
Gavel models heterogeneous throughput, while Pollux and Sia
optimize goodput~\cite{gavel2020,pollux2021,sia2023}.
DeciTrain complements resource allocation by selectively
consulting Jev for configuration ranking.

\noindent\textbf{Parallelism search and decentralized LLM training.}
Training configurations govern computation, communication, and
model state distribution~\cite{megatron2021,zero2020,fsdp2023}.
Alpa, Metis, FlexFlow, and Galvatron search distributed execution
plans~\cite{alpa2022,metis2024,jia2019beyond,miao2022galvatron}.
Yuan et al. explore geographically distributed heterogeneous
GPUs~\cite{yuan2022decentralized}, while SpiderFlow jointly
optimizes placement and parallelization~\cite{spiderflow2026}.
%DeciTrain uses a unified decision graph to prune infeasible bindings and compile performance-critical differences into bounded model inputs.
DeciTrain compiles feasible configurations into bounded,
performance-aware decision inputs.
\noindent\textbf{Learning- and LLM-assisted scheduling.}
Decima learns scheduling policies, while RLTune combines learned
priorities with optimization-based mapping~\cite{decima2019,rltune2025}.
SchedMate, ASAP, and DynaSchedBench explore LLM-assisted
scheduling and configuration selection~\cite{schedmate2025,asap2025,dynaschedbench2026},
building on advances in LLM reasoning, acting, and
optimization~\cite{yao2023tree,yao2022react,yang2024large}.
%DeciTrain restricts model assistance to feasible configurations under host-assigned GPU budgets and calibrates invocation and acceptance using paired execution evidence.
Unlike direct model-assisted scheduling, DeciTrain
isolates configuration ranking from resource control
and conditions model assistance on calibrated
execution gains.
\noindent\textbf{Execution feedback and comparisons.}
Sia updates throughput estimates from execution~\cite{sia2023},
while CausalSim estimates unobserved outcomes in trace-driven
simulation~\cite{causalsim2023}.
DeciTrain combines live profiling with matched-load,
fixed-work replays to calibrate model-assisted decisions.

\section{Conclusion}
\label{sec:conclusion}
As the first decision-model-assisted scheduler for decentralized
LLM training, DeciTrain integrates constraint-preserving
compilation, uncertainty-aware orchestration, and paired
feedback calibration with deterministic resource control.
With shared GPUs, paired calibration reduces mean
JCT by 6.0\% over Performance-Only at a 1.3\% increase
in GPU-hours.

\newpage
\bibliographystyle{plain}
\bibliography{decitrain-references}
\end{document}